\documentclass[aps,prl,reprint,superscriptaddress]{revtex4-2}

\usepackage[utf8]{inputenc}
\usepackage{standalone}

\usepackage{xspace}

\usepackage{makecell}
\usepackage{orcidlink}

\usepackage{amsmath}
\usepackage{newtxtext,newtxmath}
\usepackage{siunitx}
\usepackage[version=4]{mhchem}

\usepackage{color}

\usepackage{xcolor}

\usepackage{braket}
\usepackage[normalem]{ulem}

\DeclareSIUnit\barn{b}
\DeclareSIUnit\nuclearmagnetron{\text{\ensuremath{\mu_\text{N}}}}
\DeclareSIUnit\nuclearmagnetronsquared{\text{\ensuremath{\mu_\text{N}^2}}}

\makeatletter
\newcommand\footnoteref[1]{\protected@xdef\@thefnmark{\ref{#1}}\@footnotemark}
\makeatother

\definecolor{prlblue}{HTML}{2E3092}
\usepackage{hyperref}
\hypersetup{%
    unicode,
    pdfdisplaydoctitle,
    breaklinks=true,
    colorlinks=true,
    allcolors=prlblue,
    pdftitle={Model-Independent Nuclear Level Densities and Constraints on the Spin Distribution from a Fluctuation Analysis of High-Resolution $(d,p\gamma)$ Spectra},
    pdfauthor={}
}

\begin{document}

\title{Model-Independent Nuclear Level Densities and Constraints on the Spin Distribution from a Fluctuation Analysis of High-Resolution $(d,p\gamma)$ Spectra}
\newcommand{\ikp}{%
    Institut f\"{u}r Kernphysik,
	Technische Universität Darmstadt,
	64289 Darmstadt,
	Germany}
\newcommand{\wnsl}{%
	Wright Nuclear Structure Laboratory,
	Yale University,
	New Haven,
	CT 06520,
	USA}
\newcommand{\notredame}{%
	University of Notre Dame,
	Notre Dame,
	IN 46556,
	USA}
\newcommand{\delhi}{%
	Department of Physics and Astrophysics,
	University of Delhi,
	Delhi 110007,
	India}
\newcommand{\dopakentucky}{%
	Department of Physics and Astronomy,
	University of Kentucky,
	Lexington,
	KY 40506-0055,
	USA}
\newcommand{\dockentucky}{%
	Department of Chemistry,
	University of Kentucky,
	Lexington,
	KY 40506-0055,
	USA}
\newcommand{\duke}{%
	Department of Physics,
	Duke University,
	Durham,
	NC 27708-0308,
	USA}
\newcommand{\tunl}{%
	Triangle Universities Nuclear Laboratory,
	Durham,
	NC 27708-0308,
	USA}
\newcommand{\uncch}{%
	Department of Physics and Astronomy,
	University of North Carolina at Chapel Hill,
	Chapel Hill,
	NC 27599,
	USA}
\newcommand{\gsi}{%
	GSI Helmholtzzentrum für Schwerionenforschung GmbH,
	64291 Darmstadt,
	Germany}
\newcommand{\uws}{%
	School of Computing,
	Engineering, and Physical Sciences,
	University of the West of Scotland,
	Paisley PA1 2BE,
	United Kingdom}
\newcommand{\supa}{%
	The Scottish Universities Physics Alliance,
	Glasgow G12 8QQ,
	United Kingdom}
\newcommand{\nscl}{%
	National Superconducting Cyclotron Laboratory,
	Michigan State University,
	East Lansing,
	MI 48824,
	USA}
\newcommand{\fsu}{%
	Department of Physics,
	Florida State University,
	Tallahassee,
	FL 32306,
	USA}
\newcommand{\koeln}{%
    University of Cologne, 
    Institute for Nuclear Physics, 
    50937 Cologne, 
    Germany}
\newcommand{\usg}{%
	University of Strathclyde,
	Glasgow G4 0NG,
	United Kingdom}
\newcommand{\ess}{%
	European Spallation Source ERIC,
	224 84, Lund,
	Sweden}
\newcommand{\caen}{%
    Laboratoire de Physique Corpusculaire,
    ISMRA and Universit\'o de Caen,
    IN2P3-CNRS,
    14050 Caen Cedex,
    France}
\newcommand{\lmu}{%
	Ludwig-Maximilians-Universität München,
	Universitäts-Sternwarte,
	81679 Munich,
	Germany}
\newcommand{\mpigarching}{%
	Max-Planck Institute for Extraterrestrial Physics,
	85748 Garching,
	Germany}
\newcommand{\vysus}{%
  Vysus Group Sweden AB,
  214 21 Malmö,
  Sweden}
\newcommand{\oslo}{%
	Norwegian Nuclear Research Center and Department of Physics,
	University of Oslo,
	N-0316 Oslo, 
    Norway}

\newcommand{\ulb}{%
    Institut d’Astronomie et d’Astrophysique, 
    Université Libre de Bruxelles, CP 226, B-1050 Brussels, 
    Belgium}

\author{M.~\surname{Müllenmeister}%
	\,\orcidlink{0009-0000-6803-3835}%
}
\email{mmuellenmeister@ikp.uni-koeln.de}
\affiliation{\koeln}

\author{J.~\surname{Isaak}%
	\,\orcidlink{0000-0002-4735-8320}%
}
\email{jisaak@ikp.tu-darmstadt.de}
\affiliation{\ikp}

\author{S.~\surname{Goriely}%
	\,\orcidlink{0000-0002-9110-941X}%
}
\affiliation{\ulb}

\author{P.~\surname{von Neumann-Cosel}%
	\,\orcidlink{0000-0002-0256-5940}%
}
\affiliation{\ikp}
\affiliation{\oslo}

\author{M.~\surname{Weinert}%
	\,\orcidlink{0000-0002-1572-7734}%
}
\affiliation{\gsi}
\affiliation{\koeln}

\author{A.~\surname{Zilges}%
	\,\orcidlink{0000-0002-9328-799X}%
}
\affiliation{\koeln}

\date{\today}

\begin{abstract}
We report a model-independent
determination of nuclear level densities in the even-even tin isotopes $^{116,118,120}$Sn using a fluctuation analysis of high-resolution spectra from the $\mathrm{^{115,117,119}Sn(d,p\gamma)}$ reactions gated on $\gamma$ decays to the ground state. 
The method offers direct access to the 
density of $1^{-}$ states without assumptions about the spin-distribution function. 
The results provide experimental constraints on absolute $1^-$ level densities, their energy dependence, and the spin-parity decomposition predicted by microscopic models.
Furthermore, the derived level densities of the studied tin isotopes
are in excellent agreement with corresponding data from the Oslo method, providing independent support for the assumptions made in their analyses. 
These findings establish the $(d,p\gamma)$ fluctuation method as a 
promising tool for benchmarking microscopic nuclear level density models and 
experimental
studies towards exotic nuclei.
\end{abstract}

\maketitle

%%% INTRODUCTION

{\em Introduction}\ --
Nuclear level densities (NLDs) are key quantities for an understanding of nuclear structure and the description of the statistical properties of atomic nuclei with many important applications like nuclear reactor design \cite{Chadwick2011} or waste transmutation \cite{Salvatore2011}. 
Moreover, they are of central importance for the modeling of nucleosynthesis processes \cite{Wiedeking2024}, where the relevant nuclear reactions are described in the Hauser-Feshbach (HF) formalism~\cite{Hauser1952} treating compound-nucleus formation and decay as a statistical process. 
The HF approach is applied in excitation-energy regions where individual nuclear resonances cannot be resolved or studied in detail. 
In such cases, nuclear properties are characterized by averaged quantities describing the behavior of an ensemble of states. 
One of the most important quantities is the NLD, which specifies the number of accessible nuclear levels within a given energy interval.

Reliable experimental information on NLD is therefore crucial for benchmarking theoretical models, especially for extrapolations to exotic nuclei away from stability where experimental constraints are limited, yet their determination remains challenging. 
Essentially, there are four techniques providing %experimental 
data.
At low excitation energies, nuclear states are well separated and can be studied individually with high-resolution spectroscopy. 
This allows the total NLD to be determined by counting discrete levels. 
At the neutron separation energy $S_n$, the NLD can be deduced from the resonances populated in thermal neutron capture \cite{Capote2009}.
In lighter nuclei, proton resonances can be studied with charged-particle reactions (see, e.g., Ref.~\cite{Lokitz2004}).
In such studies, the average spacings between $s$- and $p$-wave resonances (called $D_0$ and $D_1$, respectively) provide absolute values of the NLD at $S_n$ or $S_p$ (proton separation energy) for specific spin and parity combinations depending on the quantum numbers of the target ground state (g.s.).
The NLD energy dependence below thresholds has been studied in many nuclei with the so-called Oslo method,
where a primary $\gamma$-ray spectrum is extracted from compound-nucleus decay formed in light-ion reactions \cite{Guttormsen1987,Schiller2000,Larsen2019}.
The primary $\gamma$-ray intensity is proportional to the product of the NLD and the average $\gamma$-decay probability called 
photon strength function (PSF).
Their decomposition requires external normalization based on the absolute values from the two NLD techniques described above or extrapolations of the $D_0$ systematics in cases where no experimental value is available for the nucleus of interest.
In addition, the energy dependence of the NLD over larger intervals can be investigated by the measurement of particle emission from compound nuclei (see Refs.~\cite{Voinov2024,Roy2024} for recent examples).
However, such analyses require a modeling within the HF framework with many parameters including assumptions based on the Brink-Axel (BA) hypothesis~\cite{Brink1955, Axel1962}, which makes the extraction of absolute NLD highly model-dependent.

A particular difficulty of all approaches is the lack of knowledge about the spin distribution of the excited states. 
Nuclear reactions populate only a restricted range of spins and in order to extract the total NLD assumptions about the intrinsic spin distribution must be introduced.
These models are typically constrained only weakly by experimental data, particularly in the quasicontinuum region where direct spin assignments are usually not possible. 
As a consequence, the spin distribution represents one of the main systematic uncertainties in the normalization of experimentally extracted NLD (see, e.g., Refs.~\cite{Escher2012, Ratkiewicz2019, Guttormsen2022}).

An independent experimental method capable of accessing spin-selective level densities is therefore of considerable interest. 
It provides important benchmarks for testing the validity of spin-distribution models and for validating NLD extracted with techniques such as the Oslo method. 
This is particularly relevant for recent extensions of Oslo-type approaches to unstable neutron-rich nuclei with inverse-kinematics measurements \cite{Ingeberg2020,Ingeberg2025} and the $\beta$-Oslo technique \cite{Spyrou2014, Liddick2016, Spyrou2024}.
Here, we present an approach based on the analysis of fluctuations in high-resolution spectra.
The method is model-independent except for the general assumption that the
variances of the underlying level-spacing and transition-width distributions are known. 
In the case of compound-nuclear reactions, these 
are assumed to follow random matrix theory \cite{Weidenmueller2009,Mitchell2010}. 
Furthermore, the method requires that all excited states have the same spin and parity and it is applicable in energy regions where the average level width $\Gamma$ is smaller than the average spacing $D$. 
Such conditions are well fulfilled in the energy region of certain electric or magnetic giant resonances and can be achieved utilizing the kinematic selectivity of the reactions populating them.
In the excitation-energy region and isotopes considered here, typical average level widths of $1^-$ states are of the order of $0.1$–$1$\,eV, while the average level spacings are of the order of $1$–$10$\,keV. Thus, the individual levels are well separated, but cannot be resolved experimentally due to the finite experimental energy resolution fulfilling the conditions for the fluctuation analysis.

The novelty of the present work lies in combining fluctuation analysis with a new experimental approach that substantially extends the range of its applicability. 
Previous applications of the fluctuation analysis were based on high-resolution singles excitation spectra in the energy region of giant resonances, predominantly above particle thresholds~\cite{Kalmykov2006, Kalmykov2007, Usman2011, Poltoratska2014, Bassauer2016, Martin2017}. 
In these cases, isolating the desired multipole contribution requires additional procedures such as multipole-decomposition analyses~\cite{vonNeumannCosel2019} or wavelet-based background treatments~\cite{Shevchenko2008}. 
They provide absolute NLD for a given $J^\pi$ and its energy dependence over the giant resonance, i.e., above the particle thresholds, and permit a direct comparison to microscopic models.
Here, for the first time, fluctuation analysis is applied to a nucleon-transfer reaction combined with particle-$\gamma$ coincidences in the quasicontinuum below the neutron threshold. 
In particular, the ground-state-gated $\gamma$-ray spectra provide exceptionally clean spectra with strongly suppressed spectral contaminations from other reaction channels and decay branches. 
This opens a new regime for fluctuation analyses in the excitation-energy region particularly relevant for nuclear astrophysics and statistical reaction calculations. 
It also considerably broadens the range of reactions from which spin-parity-resolved NLD information may become accessible.

In this Letter, we present a first application 
based on spectra of the $^{115,117,119}$Sn$(d,p\gamma_0)$$^{116,118,120}$Sn reactions, where $\gamma_0$ denotes the coincident $\gamma$ decay to the g.s.\ of the final nuclei.
The $(d,p)$ reaction populates negative-parity states through $L=1$ neutron transfer to available single-particle orbits above the Fermi surface. 
For $^{119}$Sn$(d,p)^{120}$Sn, the relevant $1^-$ states were shown to contain strong $(3s_{1/2})^{-1}(3p_{1/2})^{+1}$ and $(3s_{1/2})^{-1}(3p_{3/2})^{+1}$ components~\cite{Weinert2021}. 
A similar population mechanism is expected for $^{115,117}$Sn, since these odd-$A$ Sn isotopes all have a $3s_{1/2}$ g.s. configuration. 
By additionally selecting $\gamma$ decays to the $J^\pi=0^+$ g.s., predominantly $J^\pi=1^-$ states are selected due to the dominance of dipole transitions. 
At the same time, the $3s_{1/2}$ orbital has no spin-orbit partner, which suppresses corresponding spin-flip $M1$ configurations. 
Consistent with this picture, $(p,p^\prime)$ experiments show only weak $M1$ strength in this excitation-energy region compared with the dominant $E1$ strength~\cite{Bassauer2020}.
Thus, the spectra, being essentially free from contributions of other multipole excitations, represent a particularly attractive case for a fluctuation analysis.
The results not only provide an independent test of the assumptions made for an extraction of NLD in $^{116,118,120}$Sn with the Oslo method~\cite{Markova2024}, but a combination with the $D_0$ values also demonstrates the potential power to constrain the spin distribution exemplified by a comparison to the NLD models implemented in the code \texttt{TALYS}~\cite{Koning2023} widely used for modeling statistical nuclear reactions.

%%% EXPERIMENTS

{\em Experiments}\ --
A series of $(d,p\gamma)$ coincidence measurements on $^{115,117,119}$Sn was performed at beam energies of 6.8, 7.0, and 8.5\,MeV, respectively. The beam energies were optimized to provide sufficient $(d,p)$ yields in the excitation-energy region of interest while accounting for experimental limitations, in particular the neutron flux in the HPGe detectors.
Self-supporting, isotopically enriched targets were used with thicknesses of 0.34~mg/cm$^{2}$ for $^{115}$Sn, 0.35~mg/cm$^{2}$ for $^{117}$Sn, and 0.39~mg/cm$^{2}$ for $^{119}$Sn. 
Reaction products were measured with the SONIC@HORUS setup~\cite{Pickstone2017}, which integrates charged-particle and $\gamma$-ray spectroscopy for coincidence measurements with high selectivity.
Protons emitted from the $(d,p)$ reaction were detected using $\Delta E$--$E$ silicon telescope detectors 
positioned at backward angles $107^\circ$--$145^\circ$ with respect to the beam axis. 
It is noted, that although the $(d,p)$ reaction is a direct reaction, the highly excited intermediate nucleus produced by the neutron transfer can subsequently evolve into a compound state~\cite{Escher2012}.
The detection of protons at backward angles favors the selection of such compound states.
Each event was recorded in coincidence with $\gamma$ rays detected by fourteen high-purity germanium (HPGe) detectors surrounding the target chamber.
\begin{figure}
  \centering
  \includegraphics[width=1.0\columnwidth]{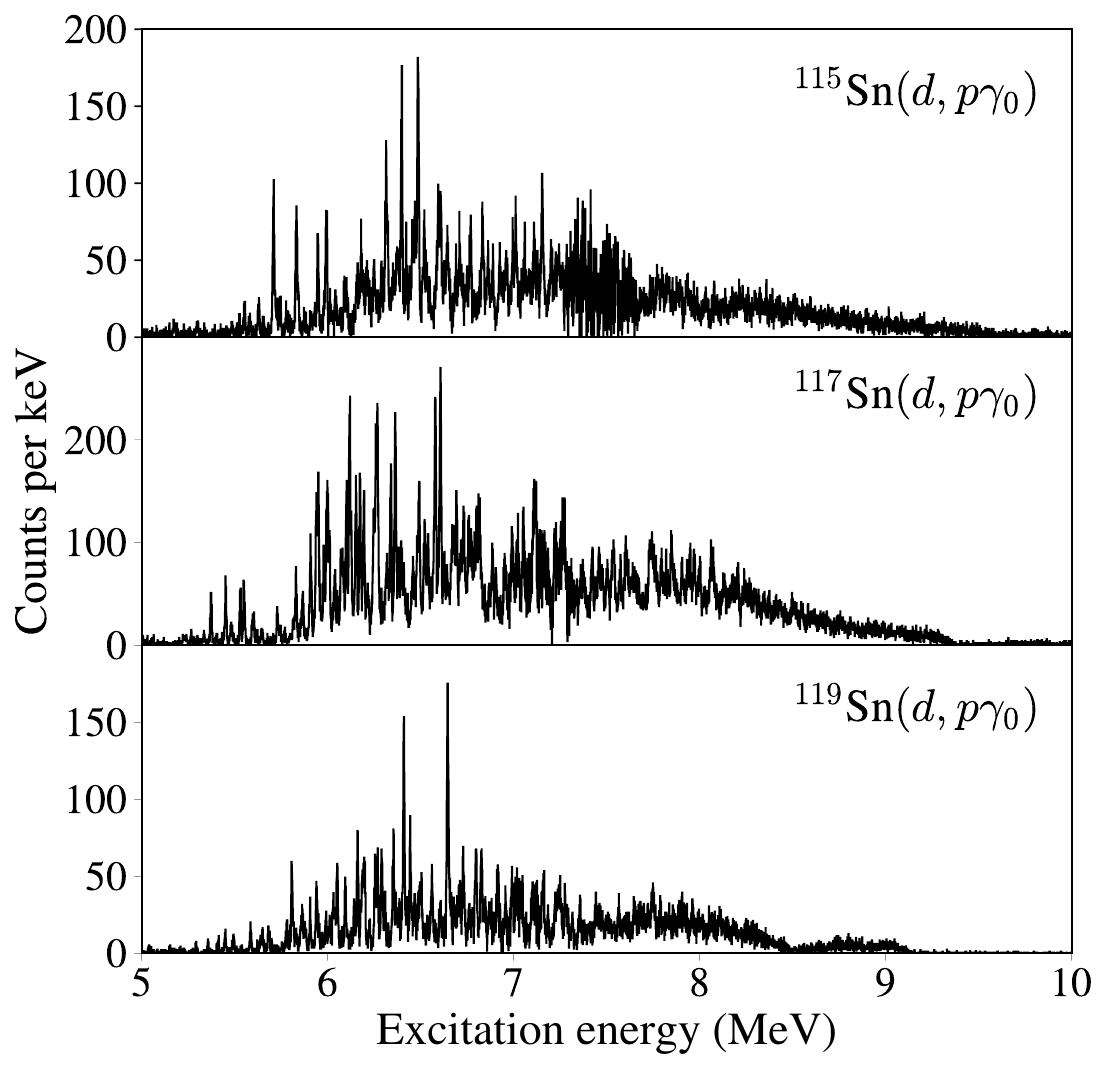}
  \caption{\label{fig::dpg_spectra}%
  Ground-state $\gamma$-decay gated spectra of the $^{115,117,119}$Sn($d,p\gamma$) reactions selecting $1^-$ states in $^{116,118,120}$Sn. 
  }
\end{figure}
The $(d,p\gamma)$ events were selected off-line by demanding a clear proton signature in the $\Delta E$--$E$ matrices and a prompt coincidence condition between proton and $\gamma$ signals. 
Doppler correction of $\gamma$-ray energies was applied event by event, based on the measured emission angles and recoil kinematics.
To isolate direct $\gamma$ decays to the g.s., a condition on the excitation energy $E = E_\gamma \pm 100$~keV was imposed, allowing a clear separation from the first excited states
in $^{116,118,120}$Sn which lie
above 1.1~MeV.
The
gating completely eliminates instrumental background arising from the detector response and 
suppresses cascades and other background contributions, resulting in clean spectra of
$J^{\pi}=1^{-}$ states populated in the reaction.
The Doppler-corrected and random-background-subtracted $\gamma$-ray spectra are presented in Fig.~\ref{fig::dpg_spectra}. 
They exhibit a dense pattern of transitions that can be attributed to discrete $1^{-}$ states in $^{116,118,120}$Sn.
The experimental resolution was characterized using narrow, isolated transitions, yielding a full width at half maximum (FWHM) of 11~keV in the Doppler-corrected $\gamma$-ray spectra.

%%% FLUCTUATION ANALYSIS

{\em Fluctuation analysis}\ --
NLD are extracted using the well-established fluctuation analysis technique~\cite{Jonson1976,Hansen1990}, which connects the fine-structure variance of a nuclear spectrum with the mean spacing of the underlying nuclear levels. 
To isolate these fluctuations, a smoothed spectrum $g_>(E)$ is created by folding the high-resolution spectrum $g(E)$ with a Gaussian of standard deviation $\sigma_{>}$ in order to remove intermediate and gross features.
The stationary spectrum
%%%
\begin{equation}
    d(E)=g(E)/g_{>}(E)
\end{equation}
%%%
then reflects the local fluctuations around a mean value. 
The fluctuations include both the physical intensity variations and the uncorrelated statistical noise from counting statistics. 
The two contributions are separated through an autocovariance analysis of $d(E)$, which exploits the fact that genuine spectral fluctuations are correlated over the experimental resolution, whereas statistical noise is not. 

A quantitative measure of the observed fluctuations in the stationary spectrum is given by the autocorrelation function
\begin{equation}
    C(\varepsilon) = \frac{\langle d(E)d(E+\varepsilon)\rangle}{\langle d(E)\rangle \langle d(E+\varepsilon)\rangle},
\end{equation}
where $\varepsilon$ denotes the energy shift. 
The experimental autocorrelation function can be described by an analytical approximation~\cite{Jonson1976}
\begin{eqnarray}
    \label{eq:autocorrtheoform}
      C(\varepsilon) \; - \; 1
      \; & = & \; \frac{\alpha  \langle D \rangle}{2
      \sigma \sqrt{\pi}} \;  \left\{ \exp
        \left( -\frac{\varepsilon^2}{4\sigma^2} \right) \; + \; \frac{1}{y}
        \exp \left( -\frac{\varepsilon^2}{4 \sigma^2 y^2} \right) \; \right . \nonumber \\
        & & \;  \left . - \;
        \sqrt{\frac{8}{1+y^{2}}} \exp \left( -
       \frac{\epsilon^{2}}{2\sigma^2 (1+y^{2})} \right) \right\}
\end{eqnarray}
with $\sigma$ representing the experimental energy resolution in terms of the standard deviation, and $y = \sigma_{>}/\sigma$.
The parameter $\alpha$ accounts for the total fluctuation variances and is given by the sum of the transition-width and level-spacing variances. 
For spectra containing a single class of states, $\alpha$ corresponds to the sum of the variances from the Porter-Thomas ~\cite{Porter1956} and Wigner~\cite{Wigner1955} distributions, yielding $\alpha = \alpha_{\mathrm{PT}} + \alpha_{\mathrm{W}} = 2 + 0.273 = 2.273$. The underlying mean level spacing is given by $\langle D \rangle$.

%%%
\begin{figure}
  \centering
  \includegraphics[width=1.0\columnwidth]{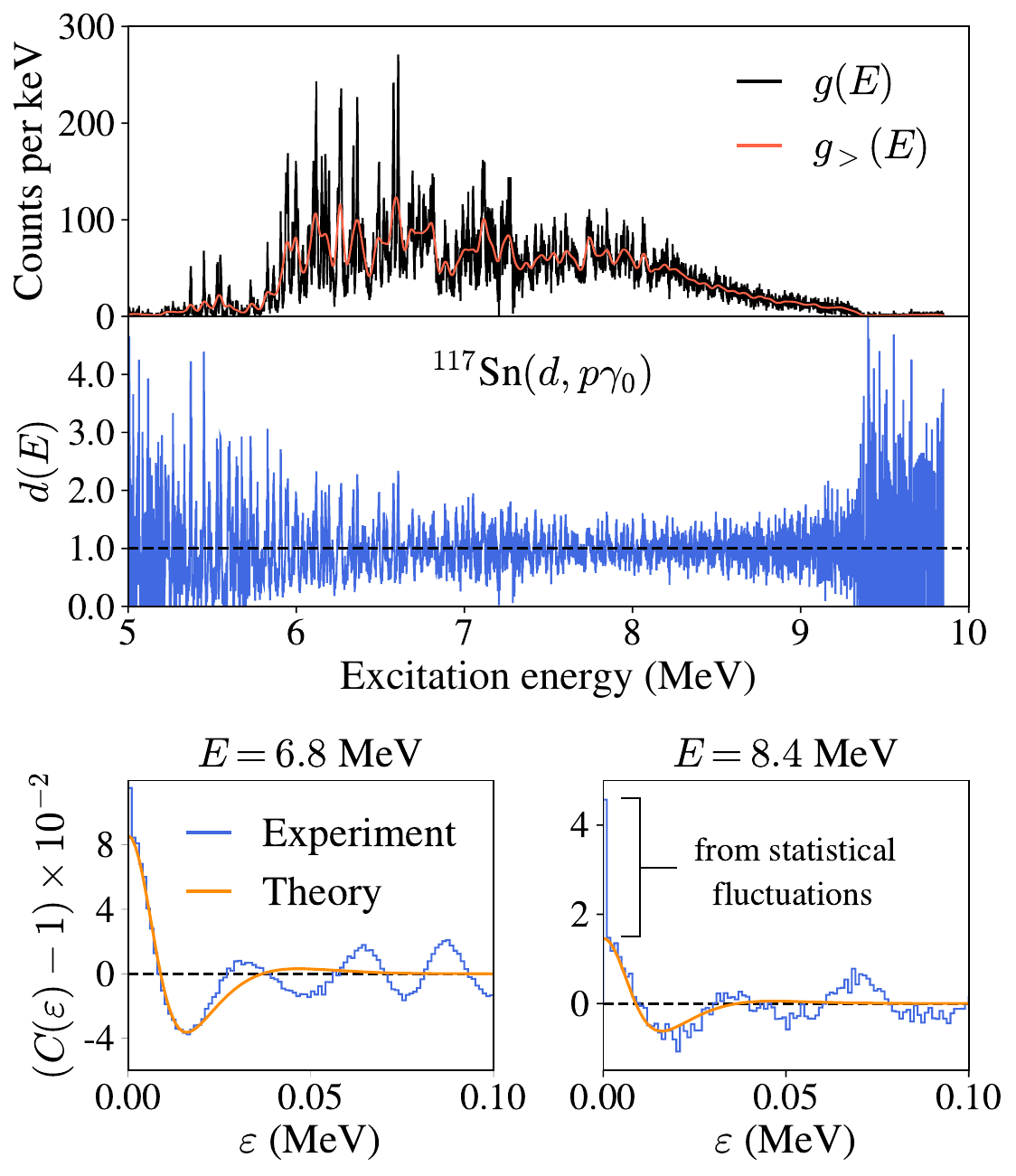}
  \caption{\label{fig::steps_fluc_ana_sn117}%
  Steps in the fluctuation analysis using the $^{117}$Sn$(d,p\gamma_0)$ reaction as an example. 
  Upper panel: Measured spectrum $g(E)$ (black) and smoothed spectrum $g_{>}(E)$ (red). Middle panel: Stationary spectrum $d(E) = g(E)/g_{>}(E)$ fluctuating around an expectation value of one (black dashed line). 
  Lower panel: Experimental (blue) and theoretical (Eq.~(\ref{eq:autocorrtheoform}), orange) autocorrelation functions for excitation
  energy bins centered at
  6.8~MeV and 8.4~MeV. See text for details.
  }
\end{figure}
%%%
The main steps of the fluctuation analysis are illustrated in Fig.~\ref{fig::steps_fluc_ana_sn117} using the $^{117}$Sn$(d,p\gamma_0)$ spectrum as example. 
In the upper panel, from the measured spectrum $g(E)$ (black), a smoothed spectrum $g_{>}(E)$ (red) is obtained by convolution with a Gaussian with $\sigma_{>} = 17$~keV, corresponding to a FWHM of $40$~keV. 
For all three isotopes, Gaussian smoothing widths of $40$-$80$~keV FWHM yield consistent NLDs within the extracted uncertainties, whereas a width of $20$~keV FWHM being close to the experimental resolution yields values approximately $30$-$40$~\% lower on average.

The stationary spectrum $d(E)$, shown in blue in the middle panel, isolates the 
intensity fluctuations around the local average normalized to one (black dashed line). 
The autocorrelation function $C(\varepsilon)$ is then evaluated for excitation-energy
intervals of 0.8~MeV
and 
the experimental resolution.
In the final step, the analytical function is evaluated at $\varepsilon = 0$
from which the mean level spacing $\langle D \rangle$ and the corresponding NLD represented by $\rho = 1/\langle D \rangle$ is determined.

There are two ways to remove the contribution to $C(0)$ from statistical fluctuations.
In previous work~\cite{Kalmykov2006,Kalmykov2007,Usman2011,Poltoratska2014,Bassauer2016,Martin2017,Markova2022}, folding with a Gaussian $\sigma_<$ using widths smaller than the experimental resolution was applied.
Here, we present an alternative approach, where 
the analytical form in Eq.~(\ref{eq:autocorrtheoform}) is fitted to the experimental autocorrelation spectrum excluding the data point at $\varepsilon = 0$.
The extrapolation back to $C(0)$ then provides the contribution of physical fluctuations. 
%Systematic studies have shown that 
Studies using high-resolution $(p,p')$ data on $^{124}$Sn~\cite{BassauerThesis} 
and $^{58}$Ni~\cite{HolzThesis} show that both approaches provide identical results within uncertainties in cases where the physical fluctuations are much larger than the statistical ones, but the method presented here is superior in cases where the true fluctuations are comparable or even smaller than the statistical signal.  
The lower panel of Fig.~\ref{fig::steps_fluc_ana_sn117} displays examples of the experimental autocorrelation functions in 1-keV binning (blue) with the fit of Eq.~(\ref{eq:autocorrtheoform}) (orange) for excitation
energy bins centered at
$6.8$~MeV and $8.4$~MeV.
The overshoot in the first bin at $\varepsilon = 0$ arising from the statistical fluctuations is indicated. 
The fluctuations around zero at larger $\varepsilon$ values are mainly caused by finite range of data uncertainties~\cite{Richter1974}.
%%%
\begin{figure}
  \centering
  \includegraphics[width=1.0\columnwidth]{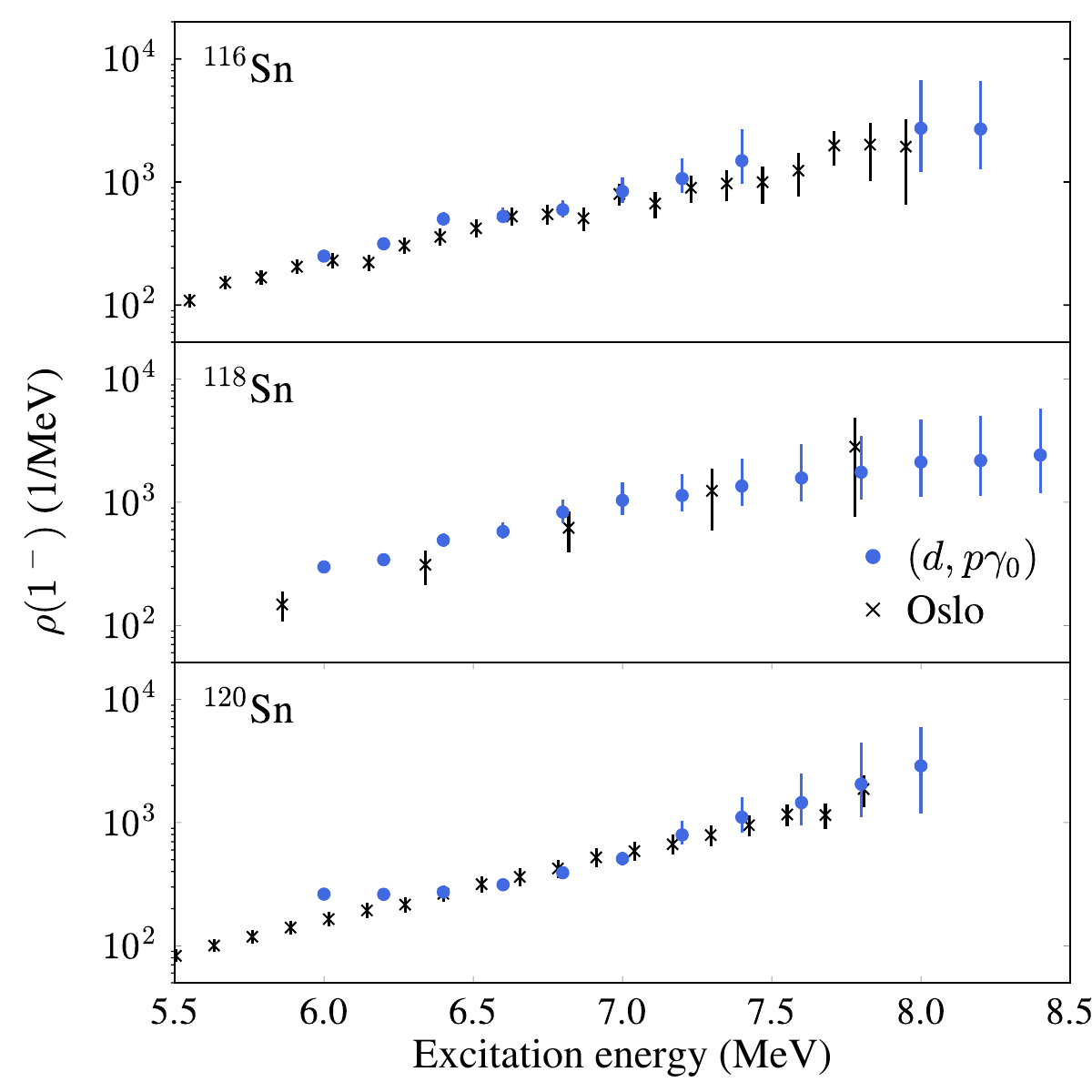}
  \caption{\label{fig::all_nlds_scaled}%
  NLD of $1^-$ states in $^{116,118,120}$Sn from the present work (blue circles) and from the Oslo method (black crosses) \cite{Markova2024}.}
\end{figure}
%%%
The extracted NLD for $1^{-}$ states in $^{116,118,120}$Sn between 6 MeV and 8.5 MeV are shown in Fig.~\ref{fig::all_nlds_scaled}. 
The uncertainties were evaluated using a Monte Carlo variation of the input spectra, while accounting for the fit uncertainties of the autocorrelation function $C(\varepsilon)$. 
The increasing uncertainties toward higher excitation energies result from the decreasing physical autocorrelation amplitude with increasing NLD, combined with the reduced ground-state coincidence statistics in this region.

%%% DISCUSSION

{\em Discussion}\ --
The deduced absolute values presented in Fig.~\ref{fig::all_nlds_scaled} serve as a test of the model assumptions in the Oslo method applied to reactions leading to the same isotopes \cite{Markova2024}. 
For the extraction of the NLD from the Oslo data, equal parity at $S_n$ was assumed together with the phenomenological NLD model and the corresponding spin distribution prescription suggested by Gilbert and Cameron~\cite{Gilbert1965}, employing an excitation-energy-dependent spin-cutoff parameter.
It is noted that the approach used in this work does not rely on an equal-parity assumption.
The present results exhibit excellent agreement with the Oslo data, showing consistency for the $1^{-}$ component with the assumptions made on the spin window populated in the respective reactions and on the underlying spin distribution.
Any energy-dependent deviations of the Oslo data compared to the present fluctuation data could reflect, among other effects, a variation of the spin-cutoff parameter with excitation energy that is not fully captured by the adopted %parametrization of the 
phenomenological model 
\cite{Gilbert1965}.
In contrast to the Oslo method, which is based on a continuum of $\gamma$-ray transitions between many different excitation energies, the present work considers exclusively $\gamma$-ray transitions to the ground state. 
Since the NLD extraction in the Oslo method depends on the PSF, the agreement with our complementary fluctuation-analysis data 
is consistent with the combined assumptions of the Oslo analysis, including the BA hypothesis and the adopted energy-dependent spin distribution, for the nuclear level ensemble populated in $(d,p)$ reactions under the present kinematical conditions, at least within the experimental uncertainties.
This is of importance, since the BA hypothesis, central to the statistical description of nuclear reactions in astrophysical applications, is theoretically questioned \cite{Johnson2015,Hung2017} and is subject to intense debate in view of 
presently available experimental data~\cite{Martin2017,Guttormsen2016,Campo2018,Scholz2020,Angell2012,Isaak2013,Netterdon2015,Isaak2019,Papst2025,Koehler2025}.
%%%
\begin{figure}
  \centering
\includegraphics[width=1.0\columnwidth]{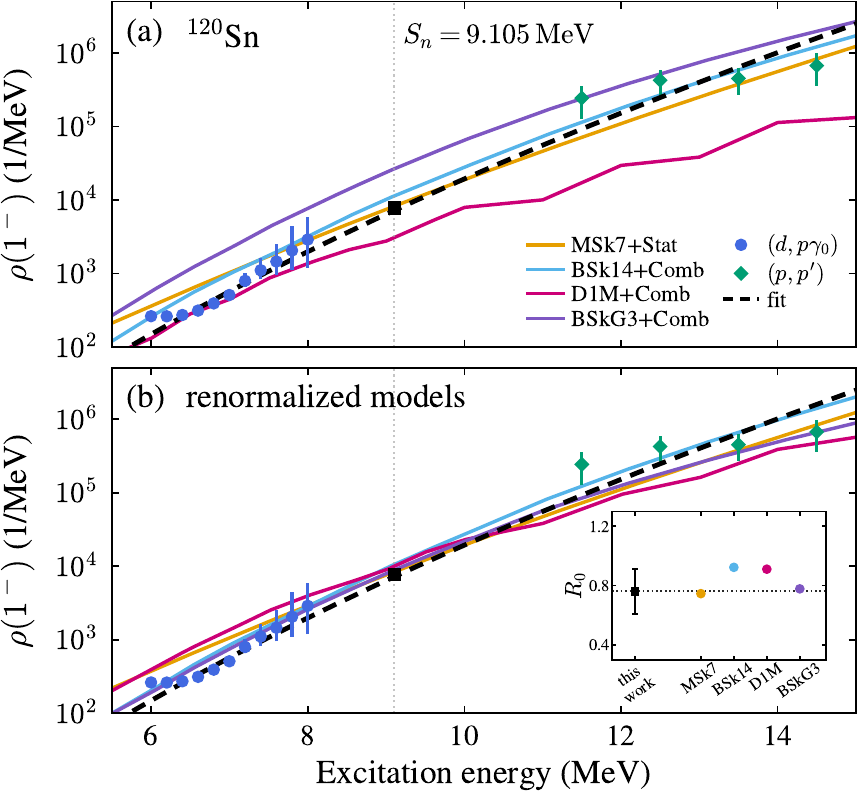}
  \caption{\label{fig::rawModels_rawRatio}%
Comparison of experimental $1^-$ NLD in $^{120}$Sn to microscopic model predictions.
(a) Absolute NLD 
from the $(d,p\gamma_0)$ and $(p,p')$ data~\cite{Bassauer2020} vs.\ 
models 
MSk7+Stat~\cite{Demetriou2001}, 
BSk14+Comb~\cite{Goriely2008}, 
D1M+Comb~\cite{Hilaire2012}, 
and
BSkG3+Comb~\cite{Grams2023, Goriely2026}. 
The black dashed line shows a fit of Eq.~(\ref{eq::rho_fit}) to the experimental data
leading
to the data point at $S_n=9.105$~MeV (black square).
(b) 
Same as (a), but
models renormalized to low-lying levels and $D_0$.
The inset shows experimental and theoretical values for $R_0$; see Eq.~(\ref{eq::R_0}.)}
\end{figure}
%%%

Owing to the availability of high-statistics and high-resolution $(p,p')$ data at higher excitation energies for $^{120}$Sn~\cite{Bassauer2020}, the following discussion focuses on this nucleus and its comparison with microscopic models. Figure~\ref{fig::rawModels_rawRatio}(a) compares the experimental $\rho(1^-)$ in $^{120}$Sn with microscopic models on an absolute scale, including both the present $(d,p\gamma_0)$ data (blue circles) and the $(p,p')$ results (green diamonds) obtained from a fluctuation analysis similar to the one presented for $^{124}$Sn \cite{Markova2022}.

The black dashed curve provides the excitation energy dependence from a least-square fit of
%%%
\begin{equation}
\label{eq::rho_fit}
  \ln \left(\rho(1^-,E)\right) = a + b\sqrt{E}
\end{equation}
%%%
to the experimental data where expression~(\ref{eq::rho_fit}) is rooted into the excitation-energy dependence expected within the Fermi gas model.
The experimental value at $S_n$ (black square), interpolated from Eq.(~\ref{eq::rho_fit}), is
$$
    \rho(1^-,S_n)=7.8^{+1.4}_{-0.8}\times10^3~{\rm MeV}^{-1}.
$$
The four colored curves show the predictions of microscopic models implemented in \texttt{TALYS}
without any normalization to discrete low-lying levels, neutron-resonance data, or the present data. 
They are based on the mean-field approach
with different interactions
supplemented either by statistical or combinatorial models
(MSk7+Stat~\cite{Demetriou2001}, 
BSk14+Comb~\cite{Goriely2008}, 
D1M+Comb~\cite{Hilaire2012}, 
and
BSkG3+Comb~\cite{Grams2023, Goriely2026}).
Such a comparison is important because microscopic models are the relevant framework for extrapolations toward exotic nuclei.
Phenomenological descriptions
can be constrained by discrete levels and neutron-resonance information near stability, but this information will be unavailable or of insufficient quality for many nuclei far from stability.
Microscopic models are therefore the only realistic option for predictive calculations in those regions. 
Testing them against model-independent results in $^{120}$Sn is consequently an essential benchmark of both their absolute scale and their excitation-energy dependence.

At the neutron threshold, the microscopic models differ substantially, with deviations from the experimental values ranging from factors of 0.29 to 2.46. Over the experimentally covered excitation-energy range of $6$ to $14.5$~MeV, MSk7+Stat and BSk14+Comb provide the best description of the energy dependence and are also in good agreement with the experimental data on an absolute scale, while D1M+Comb and BSkG3+Comb show 
larger
deviations.
This observation is specific to the $1^-$ NLD in $^{120}$Sn and should not be interpreted as a general ranking of the different microscopic models, which would require systematic spin-parity-resolved data over a broader range of nuclei.
%%%
Figure~\ref{fig::rawModels_rawRatio}(b)
presents the same comparison
after renormalization
of the models
to low-lying discrete levels and 
$D_0$ (see Ref.~\cite{Goriely2026} for details).
As expected, this
brings most model predictions into closer agreement to the experimental value at $S_n$
with
factors ranging from 0.9 to 1.4.

To further probe the spin and parity decomposition of the NLD at $S_n$, the dimensionless ratio
  \begin{equation}
  %\[
  \label{eq::R_0}
  R_0=\frac{\rho(1^-,S_n)}{\rho_{D_0}}
  \end{equation}
  %\]
is
presented in the 
inset
of Fig.~\ref{fig::rawModels_rawRatio}(b), where $\rho_{D_0}$ denotes the NLD inferred from $s$-wave neutron-resonance spacings, $\rho_{D_0}=\rho(0^+)+\rho(1^+)$. 
For $^{120}$Sn, the adopted experimental value $D_0=95(14)$~eV~\cite{Mughabghab2018} corresponds to $\rho_{D_0}=1.05(16)\times10^4~{\rm MeV}^{-1}$. 

The present experimental data give $R_0=0.76(15)$. The renormalized models generally reproduce this value. MSk7+Stat gives $R_0=0.75$, while BSkG3+Comb gives $R_0=0.78$, both close to the experimental value. 
BSk14+Comb and D1M+Comb predict somewhat larger ratios, $R_0=0.92$ and $0.91$, respectively, placing them at the upper edge of the experimental uncertainty band. 
The present $^{120}$Sn data constrain not only the overall NLD normalization to discrete levels and neutron-resonance information, but also the underlying spin and parity decomposition at $S_n$. In particular, $R_0$, which compares the experimentally constrained $1^-$ NLD with the positive-parity spin window fixed by neutron resonances, provides a sensitive benchmark for the spin and parity distributions at the neutron threshold.

%%% SUMMARY

{\em Summary and outlook}\ --
Absolute spin-parity-resolved NLDs for $J^\pi=1^-$ states in $^{116,118,120}$Sn were determined from a fluctuation analysis of high-resolution $^{115,117,119}$Sn$(d,p\gamma_0)$ coincidence spectra.
The selectivity of the reaction, combined with the requirement of direct ground-state $\gamma$ decay, provides a clean ensemble of $1^-$ states below the neutron threshold and extends the fluctuation method into the excitation-energy region relevant for statistical reaction modeling.
The resulting $1^-$ NLDs agree with the corresponding Oslo data for the same nuclei, showing consistency with the spin-window and spin-distribution assumptions entering their analyses, while the combination with neutron-resonance data provides an additional constraint on the relative spin-parity distribution at $S_n$.

The $^{120}$Sn data additionally present a direct benchmark for NLD models. 
Microscopic predictions differ strongly in both normalization and excitation-energy dependence, demonstrating the need for experimental tests on an absolute scale.
The ratio
$R_0$ constrains not only the absolute normalization, but also how the 
level density is partitioned over spin and parity.
The demonstrated approach is not restricted to $(d,p)$ 
reactions and may be extended to other selective (transfer) reactions, providing access to complementary spin-parity classes and thus additional constraints on the spin distribution.
For example, nuclear resonance fluorescence (NRF)~\cite{Zilges2022} can provide complementary access to dipole-excited
states, while $\beta$ decay and $\beta$-Oslo studies~\cite{Spyrou2014, Liddick2016, Spyrou2024} offer a path toward unstable nuclei where discrete level schemes and neutron-resonance spacings are often incomplete or unavailable.
Furthermore, studies of the $(d,p\gamma)$ reaction with exotic nuclei are part of the early high-profile program at FRIB \cite{Brown2025}.
In such cases, spin-parity-resolved NLDs derived from the presented fluctuation analysis technique could serve as independent anchor points in the quasicontinuum and help reduce the systematic uncertainties associated with spin distributions in Oslo-type and Hauser-Feshbach analyses.

A second important extension is of methodological nature.
The present analysis exploits the favorable case of a spectrum dominated by a single class of states, for which the fluctuation variance can be related directly to one mean level spacing.
Future applications to NRF, $\beta$ decay, or less selective reactions may contain two or more spin-parity classes.
Developing a multi-class fluctuation analysis, in which the observed variance is decomposed into contributions from several components with different intensities, spacings, and width distributions, would make it possible to extract or constrain more than one partial NLD from the same spectrum.
This would turn the method from a benchmark
for a specific
$J^\pi$ component into a more general experimental constraint on the spin-parity decomposition of the NLD.

{\em Acknowledgments} --
The authors acknowledge fruitful discussions with the participants of the ECT* Workshop on "Neutron-Capture Reactions for Astrophysical Processes" (Trento, 2025).
This work has been funded  by the Deutsche Forschungsgemeinschaft (DFG, German Research Foundation) under contracts SFB~1245 (Project ID 279384907), ZI~510/10-2 (Project ID 460150577), GRK~2891 “Nuclear Photonics” (Project ID 499256822), and by the Research Council of Norway through its grant to the Norwegian Nuclear Research Centre (Project 341985).
S.G. is F.R.S.-FNRS research associate.
Part of this work was performed within the IAEA Coordinated Research Project on Updating Nuclear Level Densities for Applications (F41034) - agreement 28632.

\bibliography{bibliography}

\end{document}